\documentclass[final,3p,authoryear]{elsarticle}
\usepackage{lmodern}
\usepackage{amssymb}
\usepackage{amsmath}
\usepackage{float}
\usepackage{tabularx}
\usepackage{booktabs}
\usepackage{amsthm}
\usepackage{longtable}
\usepackage{graphicx}
\usepackage{caption}
\usepackage{subcaption}
\usepackage[section]{placeins}

\usepackage{ltablex}
\usepackage{xcolor}
\usepackage{booktabs}
\usepackage{graphicx}
\usepackage{threeparttable}
\usepackage{wrapfig}
\usepackage{needspace}

\keepXColumns

\makeatletter
\def\ps@pprintTitle{%
 \let\@oddhead\@empty
 \let\@evenhead\@empty
 \let\@oddfoot\@empty
 \let\@evenfoot\@empty
}
\makeatother

\begin{document}

\begin{frontmatter}
\title{A Quantum Stochastic Walk Framework for Traffic User Equilibrium}


\address[A]{Department of Electrical and Computer Engineering,
University of Western Ontario, Ontario, Canada}

\address[B]{Department of Civil Engineering and Building Engineering,
University of Sherbrooke, Quebec, Canada}

\author[A]{Xuanyu Zhou}
\author[A,B]{Yili Tang\corref{cor1}}
\ead{yili.tang@usherbrooke.ca}

\cortext[cor1]{corresponding author}

\begin{abstract}
Route choice and traffic congestion affect each other. Travelers choose routes based on local road conditions, while their choices change link flows and travel times. This paper develops a quantum stochastic walk user equilibrium (QSW-UE) model for route choice and traffic assignment. The model separates physical position from cognitive state. The Hamiltonian changes only the cognitive state, while marked Lindblad jumps produce all physical movements. Therefore, every traveler who reaches the destination has a complete and unique link-by-link route record. Local decisions can include travel time, turn cost, route information, and familiarity. A fixed-point procedure connects these decisions with congestion.

The model is tested on a network with five nodes, eight links, six routes, and a demand of 1,000 vehicles. The QSW-UE result with $\omega=0.5$ is compared with the Fisk Logit stochastic user equilibrium. QSW-UE assigns more traffic to longer routes through node $C$ and produces a different congestion pattern. By the horizon $T=50$, 96.72\% of the probability reaches the destination. The complete route-record mass equals the destination probability, with a numerical difference of only $4.44\times10^{-16}$. These results show that the model gives different route flows from Fisk Logit while keeping route records and network flows consistent. The study provides a new behavioral mechanism for user equilibrium and demonstrates the fundamental equilibrium properties with quantum stochastic walk.
\end{abstract}


\end{frontmatter}

\section{Introduction}
\label{sec:introduction}

Route choice and traffic congestion are mutually dependent. Travelers respond to travel time, turning conditions, available information, and familiarity with the network. Their decisions determine link flows and consequently affect the travel times experienced by other travelers. Representing this interaction is challenging because a road network may contain many feasible and overlapping routes, while route-choice probabilities must remain consistent with congestion-dependent costs. Travelers may also reconsider their routes during a trip rather than selecting a complete path before departure.

Classical models provide an organized foundation for analyzing this problem. Deterministic user equilibrium assumes that travelers select minimum cost routes \citep{Wardrop1952, Sheffi1985}, whereas stochastic user equilibrium allows differences in perceived costs and route choices \citep{DaganzoSheffi1977, Fisk1980}. Logit models are widely used because they provide a simple relationship between route utility and choice probability. However, path-based Logit models normally require a predefined route set and may produce unrealistic substitution patterns when routes overlap substantially \citep{CascettaEtAl1996}. Link-based models reduce the dependence on complete-route enumeration by describing route choice as a sequence of local movements \citep{Fosgerau2013, ben2013impact, de2020route, qiu2024routesformer}. These models nevertheless rely primarily on classical probabilities and do not explicitly represent a latent decision state that evolves as travelers receive information and make successive choices.

Quantum probability provides a possible framework for representing state-dependent and context-dependent decisions. Quantum states and measurement operators provide mathematical tools for describing uncertainty, interference, and order effects \citep{BusemeyerBruza2012, PothosBusemeyer2013, HancockEtAl2020}. The generalized Born rule connects a latent cognitive state with the probability of an observable choice. A positive operator-valued measure (POVM) represents the available alternatives, and the probability of each outcome depends jointly on the current cognitive state and the corresponding measurement operator \citep{born1926quantenmechanik, DaviesLewis1970}.

Previous transportation studies have applied quantum probability to route choice, stated and revealed preferences, and path-choice models with interference effects \citep{Vitetta2016, yu2018quantum, DiGangiVitetta2021}. This literature demonstrates the potential of quantum probability for representing contextual and sequential aspects of travel behavior. Most existing applications focus on complete alternatives, aggregate choice probabilities, or interference adjustments to utilities on path. A remaining challenge is to integrate an evolving cognitive state with directed movements and congestion-dependent network equilibrium.

This study develops a quantum stochastic walk user equilibrium (QSW-UE)  model to address this challenge. A quantum stochastic walk (QSW) combines coherent quantum walk evolution with stochastic transitions in a framework \citep{Whitfield2010}. The proposed model separates the traveler’s physical position from the latent cognitive state. Physical position is represented by directed link states that retain both the current location and the direction of arrival. This representation allows the model to distinguish turning movements, restrictions, and different decision contexts at the same intersection.

Also, Hamiltonian evolution acts only on the cognitive state and represents changing associations among feasible downstream movements. The Born rule measurement, particularly a POVM, converts the cognitive state into probabilities for the feasible next link choices. Local travel time, turn cost, information, and familiarity enter the operators used to determine these probabilities. Observable physical movements are generated only through directed Lindblad jumps \citep{Gorini1976, Lindblad1976}. Cognitive evolution can therefore influence subsequent choices without directly moving the traveler or creating an unrecorded physical transition.

The model also incorporates congestion through a fixed-point relationship. Link flows determine travel times, and the resulting travel times affect local utilities, cognitive Hamiltonians, measurement operators, and directed jump rates. Marked quantum jump trajectories connect the Lindblad dynamics with observable movement sequences \citep{Molmer1993, PlenioKnight1998}. Each completed sequence of marked jumps identifies an ordered complete link-by-link route. The resulting route probabilities determine route and link flows. A QSW user equilibrium is reached when these flows reproduce the congestion conditions used to construct the route-choice process.

A numerical experiment is conducted on a directed network with one OD pair, five nodes, eight links, and six feasible routes. The proposed QSW-UE model is compared with the conventional Fisk Logit stochastic user equilibrium under the same travel demand and congestion functions. The two models produce substantially different equilibrium flow patterns. QSW-UE assigns more flow to longer routes passing through specific nodes, and its route flows are not monotonically ordered by the final route costs. This result reflects the influence of sequential transitions with Hamiltonian evolution, which are absent from the path-based Logit probability. By the decision horizon, \(96.715\%\) of the initial probability mass reaches the destination, which can be interpreted as special circumstances such as a vehicle changing destination or an accident preventing completion of the route.

The remainder of this paper is organized as follows. Section~\ref{sec:literature_review} reviews Logit probability, quantum probability in travel behavior, and quantum algorithms in transportation. Section~\ref{sec:problem_setting} defines the network problem and related notations. Section~\ref{sec:Meth} presents the QSWUE formulation. Section~\ref{sec:Experiment} describes the numerical experiment and comparative results. Section~\ref{sec:Con} concludes the paper and discusses future research.

\section{Literature Review}
\label{sec:literature_review}

\subsection{Logit route-choice probability and stochastic assignment}
\label{subsec:LR Logit}
The Logit route-choice model is rooted in random utility theory. A traveler is assumed to associate each feasible route with a utility consisting of an observed component and an unobserved random component. Assuming that the random utility errors are independently and identically distributed according to an extreme value distribution, the probability of selecting a route takes the multinomial Logit form \citep{McFadden1974,ben1999discrete}. The route-choice probability becomes part of a traffic assignment model when it is coupled with network congestion. With Wardrop’s user equilibrium principle, in deterministic user equilibrium, all used routes between the same origin and destination have equal and minimum travel costs \citep{Wardrop1952, Sheffi1985}. Stochastic user equilibrium relaxes these assumptions by allowing perceived route costs to differ across travelers. In stochastic traffic assignment, Logit route-choice probabilities have a closed form, but computing equilibrium flows can require iteration because route costs depend on congestion \citep{DaganzoSheffi1977, Fisk1980,maher1998algorithms}. When routes share many links, standard Logit can overestimate their combined choice probability, motivating corrections for route overlap \citep{CascettaEtAl1996}. Overlap corrections improve substitution patterns, but predicted probabilities typically depend on which routes are included, and generating a suitable route set becomes harder as networks grow. Modeling routes as successive link choices \citep{akamatsu1996cyclic} allows recursive Logit to accommodate an unrestricted choice set without enumerating paths, while related formulations clarify the connection between Logit-based stochastic equilibrium and deterministic equilibrium \citep{gentile2018new, Fosgerau2013}.

Nevertheless, Logit models remain based on classical probability and scalar utility. Once the available alternatives and their utilities are specified, the probability of each alternative is determined by the Logit function. The model does not naturally represent a latent decision state whose evolution depends on the order of previous choices. It also does not allow an unresolved evaluation of several possible movements to influence a later decision through interference. Random coefficients, nesting structures, path-overlap corrections, and additional explanatory variables can improve behavioral flexibility, but these extensions retain the same underlying classical probability framework \citep{vovsha1998link, prato2014estimating, li2016incorporating, duncan2020path}. These limitations motivate the consideration of alternative probability structures. Quantum algorithms offer one possible response to the computational difficulty of transportation optimization, whereas quantum probability offers a different response to the behavioral limitations of classical route-choice probability.

\subsection{Quantum probability}
\label{subsec: LR QuanPro}

A central contribution of quantum probability to decision modeling is its representation of probabilities as jointly dependent on a latent state and the context in which an outcome is observed. This representation follows the Born rule, which connects a latent state with the probability of an observable outcome \citep{born1926quantenmechanik}. The same cognitive state can therefore generate different probabilities under different decision contexts. Although originally developed within quantum mechanics, this mathematical structure has provided a basis for modeling cognition and decision-making \citep{PothosBusemeyer2013,bruza2015quantum}. Quantum dynamic models provide an alternative to classical Markov descriptions of human decision-making, while interference offers a common mechanism for representing empirical violations of classical rational decision theory without introducing a separate adjustment for each observed anomaly \citep{busemeyer2006quantum,pothos2009quantum}. In transportation, this distinction between resolved and unresolved possibilities has been incorporated into quantum utility models of route choice, and the relationship between stated and revealed preferences has been modeled within a unified quantum-cognition framework \citep{Vitetta2016,yu2018quantum}. The combination of quantum and random utility has made it possible to consider route overlap and quantum interference within a common path-choice formulation \citep{HancockEtAl2020, DiGangiVitetta2021, vitetta2025path}. 

Despite these developments, transportation applications of quantum probability remain at an early stage. The studies reviewed here primarily address specific choice contexts, small networks, or aggregate route probabilities, and their empirical evidence remains limited relative to the extensive validation of random utility models. A further gap concerns the integration of behavioral dynamics with network equilibrium. Existing applications largely represent route choice as a selection among complete alternatives or focus on aggregate choice probabilities, leaving limited integration of the traveler's incoming link, latent cognitive-state evolution, sequential decisions, and congestion feedback within a single equilibrium framework. This gap motivates the development of a framework connecting cognitive evolution with traveler movements.

\subsection{Quantum methods in transportation}
\label{subsec: LR Quan Al}

Some transportation optimization problems can be expressed through unconstrained binary optimizations, especially the quadratic ones (QUBOs) and polynomial ones (PUBOs), Ising models, or related graph-based formulations. These representations have supported vehicle redistribution among alternative routes to reduce congestion and the formulation of vehicle routing objectives for quantum annealing \citep{neukart2017traffic,syrichas2017large,stollenwerk2019quantum,inoue2021traffic,domino2023quantum}. Hybrid quantum--classical computation has enabled traffic flow optimization to be implemented on a D-Wave quantum annealer despite limitations in hardware size and connectivity, with classical preprocessing and decomposition supporting the quantum computation \citep{neukart2017traffic,syrichas2017large, salloum2025mini, shikanai2026large}. For gate-based computation, comparisons of routing formulations have considered their suitability for the variational quantum eigensolver (VQE) and the quantum approximate optimization algorithm (QAOA) \citep{harwood2021formulating, villanueva2025hybrid,cooper2021exploring,hodson2020finding}. Transport network design has been formulated to select links for capacity improvements while accounting for the resulting traveler response, and scenario-based stochastic time-dependent shortest path formulations have addressed routing when link travel times vary across time \citep{dixit2023quantum,dixit2024quantum}. Quantum walks have also been used to model how drivers’ exit choices contribute to fluctuations in expressway traffic and how traffic volumes vary together across an urban road network \citep{li2022modeling,9721148,TAN2024129849}. 

Despite this progress, practical application remains at an early stage. Current quantum devices are constrained by limited qubit counts, sparse hardware connectivity, noise, and short coherence times. Transportation formulations may also require additional binary variables to encode operational constraints and flow conservation, increasing the computational representation beyond the size of the original problem. The demonstrated ability to formulate transportation problems for quantum computation therefore leaves substantial challenges in scaling these approaches to larger networks and more detailed operational settings. Although experiments have implemented discrete-time walks using qubits on hardware and some processors have simulated specific Lindblad systems \citep{wang2024first,burdine2025efficient,dubovitskii2026experimental}, a proposed QSW framework of congestion-dependent user equilibrium needs to be investigated first.

\subsection{Research gap and motivation}

Logit-based stochastic user equilibrium models provide a mechanism for converting route costs into probabilities and linking travelers’ choices with congestion. However, conventional path-based Logit models may require a predefined route set and can produce unrealistic substitution patterns when routes overlap. Link-based models reduce the dependence on explicit route enumeration by representing a route as a sequence of local choices, but these models still rely on classical probabilities and scalar utilities. They do not directly represent an evolving cognitive state through which previous decisions, available information, and the order of local choices may affect subsequent probabilities. Moreover, applications in transportation have demonstrated the potential of quantum utility and quantum cognition for route choice and traffic assignment. Nevertheless, most existing applications focus on complete alternatives and aggregate choice probabilities. They generally do not jointly represent the traveler’s incoming directed link, the evolution of a separate cognitive state, successive decisions, and congestion feedback at equilibrium. As a result, there remains a methodological gap between quantum probability choice models and sequential link-based traffic assignment. Also, the primary objective of quantum algorithms is to improve the computational solution of transportation optimization problems. However, translating a routing or network problem into a QUBO, Ising model, or variational quantum circuit does not change the behavioral rule through which travelers evaluate alternatives. These approaches generally retain deterministic cost minimization. Quantum computation alone therefore does not provide a model of sequential travel behavior. Therefore, this study addresses these gaps by developing a quantum stochastic walk user equilibrium (QSW-UE) model. The proposed QSW-UE framework separates the traveler’s physical position from the latent cognitive state. Physical position is represented by directed-link states, which preserve both the current location and the direction of arrival. Hamiltonian evolution acts only on the cognitive register, while a Born rule POVM converts the cognitive state into probabilities for feasible next link decisions. Observable physical movements are generated by marked Lindblad jumps, so every completed trip has an ordered link-by-link route record. These route probabilities are then coupled with travel times through a fixed-point condition. The QSW-UE framework therefore connects elements that have been studied separately, including stochastic assignment, sequential link-based route choice, and quantum probability decision dynamics. This distinction allows the proposed model to be evaluated against the conventional Fisk Logit stochastic user equilibrium while examining differences in equilibrium route flows and congestion.

The main contributions of this study are as follows:

\begin{enumerate}
    \item We develop a physical and cognitive representation of sequential route choice. The Hamiltonian acts only on the cognitive state, whereas physical movements are generated only by directed Lindblad jumps. This separation preserves cognitive coherence while ensuring that every traveler who reaches the destination has a complete and uniquely identifiable link-by-link route record.

    \item We introduce a local decision mechanism that incorporates congestion, turn inconvenience, route information, and familiarity. A POVM determines the probabilities of feasible outgoing movements, while Kraus operators describe how the traveler's cognitive state changes after each observed movement. This provides a consistent connection between internal deliberation and realized route choice.

    \item We formulate a QSW user equilibrium in which route probabilities and network flows are determined jointly. It allows systematic comparison with the Fisk Logit stochastic user equilibrium and QSW affects route choice, congestion, and equilibrium flow patterns.
\end{enumerate}

\section{Problem Setting}
\label{sec:problem_setting}

Consider a finite directed transportation network $G=(N,A)$, where $N$ is the set of nodes and $A$ is the set of directed links. Let $\mathcal W$ denote the set of origin--destination (OD) pairs. For each OD pair $w=(o_w,d_w)\in\mathcal W$, the fixed travel demand is $q_w$. Each link $a\in A$ carries a flow $x_a$ and has a congestion-dependent travel time $t_a(x_a)$. Route choice and congestion are therefore interdependent: travelers respond to link travel times, while their choices determine the link flows from which those travel times are calculated.

Travelers are assumed to form routes through a sequence of local movements. A directed link $a=(i,j)$ records both the current node $j$ and the node $i$ from which the traveler arrived. This representation distinguishes movements that reach the same intersection from different directions and allows turn costs, turn restrictions, and one-way travel to be represented. For OD pair $w$, let $A_w\subseteq A$ be the feasible directed subnetwork. A movement from link $a$ to link $b$ is feasible when the head of $a$ is the tail of $b$ and the movement is allowed in $A_w$.

To represent entry and completion, $s_w$ and $g_w$ denote virtual origin and absorbing destination states, respectively. A feasible complete route is an ordered sequence
\begin{equation}
r=(s_w,a_1,\ldots,a_m,g_w),
\qquad r\in\mathcal R_w,
\label{eq:problem_route}
\end{equation}
in which every pair of consecutive states defines a feasible directed movement. Here, $\mathcal R_w$ is the set of feasible complete routes for OD pair $w$. Retaining the order of the links is important because two routes may visit the same nodes or share several links while representing different sequences of local decisions.

The modeling objective is to determine route and link flows that are consistent with both sequential route choice and congestion. Given a trial link-flow vector $x$, the corresponding link travel times influence the QSW route-choice process. Solving that process produces a probability $P_{wr}^{\mathrm{QSW}}(x;\Theta,T_w)$ for each complete route $r$, where $\Theta$ denotes the behavioral and dynamic parameters and $T_w$ is the decision horizon. The induced route flow is $q_wP_{wr}^{\mathrm{QSW}}$, and the route flows are aggregated to obtain new link flows.

A QSW user equilibrium is a link-flow vector $x^*$ satisfying
\begin{equation}
x_a^*
=
\sum_{w\in\mathcal W}
\sum_{r\in\mathcal R_w}
\delta_{ar}q_w
P_{wr}^{\mathrm{QSW}}(x^*;\Theta,T_w),
\qquad a\in A,
\label{eq:problem_qswue}
\end{equation}
where $\delta_{ar}$ is the number of times route $r$ traverses link $a$, taking values in $\{0,1\}$ when the route contains no repeated links. Thus, the equilibrium condition requires the flows generated by QSW route choices to reproduce the congestion conditions used to evaluate those choices. The construction of the physical and cognitive state, the QSW dynamics, and the calculation of complete-route probabilities are presented in the following section.

\begingroup
\small
\begin{longtable}{@{}p{0.32\textwidth} p{0.64\textwidth}@{}}
\caption{Key notation used in the QSW-UE model.}
\label{tab:notation}\\
\toprule
\textbf{Symbol} & \textbf{Definition} \\
\midrule
\endfirsthead

\multicolumn{2}{l}{\tablename\ \thetable{} (continued)}\\
\toprule
\textbf{Symbol} & \textbf{Definition} \\
\midrule
\endhead

\midrule
\multicolumn{2}{r}{\footnotesize Continued on next page}\\
\endfoot

\bottomrule
\multicolumn{2}{@{}p{\dimexpr0.96\textwidth+2\tabcolsep\relax}@{}}{\footnotesize
Other symbols are defined where introduced in the methodology.}\\
\endlastfoot

$G=(N,A)$ & Directed network with node set $N$ and link set $A$. \\
$w\in\mathcal W$, $q_w$ & OD pair and its travel demand. \\
$r\in\mathcal R_w$ & Complete ordered route for OD pair $w$. \\
$x_a$, $f_{wr}$ & Link flow and OD-specific route flow. \\
$t_a(x_a)$ & Congestion-dependent link travel time. \\
$\delta_{ar}$ & Number of traversals of link $a$ in route $r$. \\
$s_w$, $g_w$ & Virtual origin and absorbing destination states. \\
$\mathcal H_{P,w}$, $\mathcal H_{C,w}$ & Physical and cognitive Hilbert spaces. \\
$\rho_w(t)$ & Joint physical--cognitive density matrix. \\
$H_w(x)$ & Position-controlled cognitive Hamiltonian. \\
$E_{b\mid p,w}(x)$ & POVM effect for choosing successor $b$ from state $p$. \\
$M_{b\mid p,w}(x)$ & Cognitive measurement and state-update operator. \\
$L_{bp,w}(x)$ & Lindblad jump operator for physical movement $p\to b$. \\
$\omega$ & Coherent--dissipative mixing parameter, $0<\omega\leq1$. \\
$t$, $T_w$ & Decision time and OD-specific decision horizon. \\
$W_{wr}$ & Unconditional probability of completing route $r$ by $T_w$. \\
$\mathsf A_w$ & Probability of reaching the destination by $T_w$. \\
$P_{wr}^{\mathrm{QSW}}$ & Route probability conditional on arrival by $T_w$: $W_{wr}/\mathsf A_w$. \\
$\Theta$ & Behavioral and dynamic model parameters. \\
$x^\star$ & Equilibrium link-flow vector. \\
\end{longtable}
\endgroup

\section{Methodology}
\label{sec:Meth}

\subsection{Network with physical and cognitive representation}
\label{subsec:Network Pre}

Let a finite directed graph represent the transportation network

\begin{equation}
G=(N,A),
\label{eq:network}
\end{equation}

where $N$ is the set of intersections and $A$ is the set of directed links.
Let $\mathcal{W}$ denote the set of origin-destination (OD) pairs. For each OD pair $w=(o_w,d_w)\in\mathcal{W}$, let $q_w\geq0$ be the corresponding travel demand. Let

\begin{equation}
x=(x_a)_{a\in A}
\end{equation}

denote the physical link-flow vector, where $x_a$ is the flow on link $a$.

Each link has a congestion-dependent travel time

\begin{equation}
t_a=t_a(x_a),
\label{eq:link_time}
\end{equation}

where $t_a(\cdot)$ is continuous and non-decreasing. For example, the Bureau of Public Roads function \citep{BPR1964} can be used

\begin{equation}
t_a(x_a)
=
t_a^0
\left[
1+\alpha_a
\left(
\frac{x_a}{C_a}
\right)^{\gamma_a}
\right].
\label{eq:bpr}
\end{equation}

Here, $t_a^0$ is the free-flow travel time, $C_a$ is the capacity of link $a$, and $\alpha_a\geq0$ and $\gamma_a\geq1$ are link-specific congestion parameters.

Let

\begin{equation}
|a\rangle,
\qquad
a=(i,j)\in A,
\label{eq:link_state}
\end{equation}

denote the state in which a traveler has traversed link $a=(i,j)$ and is currently located at intersection $j$. This representation retains the entering direction and therefore allows turn costs and turn restrictions to be represented \citep{winter2002modeling}. It is consistent with the sequential link-choice perspective used in recursive route-choice models \citep{Fosgerau2013}.

For each OD pair $w$, define the set of feasible directed-link transitions
as

\begin{equation}
\mathcal{T}_w
=
\left\{
(a,b):
\operatorname{head}(a)=\operatorname{tail}(b),
\;
a,b\in A_w
\right\},
\label{eq:transition_set}
\end{equation}

where $\operatorname{tail}(a)$ and $\operatorname{head}(a)$ denote the tail and head nodes of directed link $a$, respectively, and $A_w\subseteq A$ is the feasible subnetwork associated with OD pair $w$. Illegal turns and links that cannot lead to destination $d_w$ are excluded.

\begin{figure}[htbp]
    \centering
    \includegraphics[width=\linewidth]{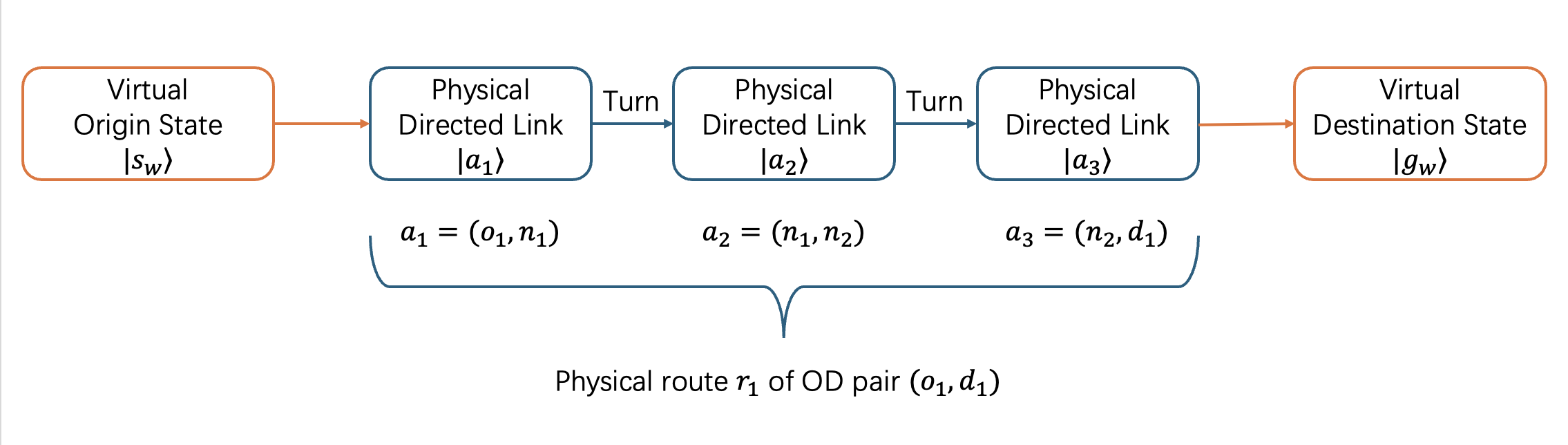}
    \caption{Quantum route illustration.}
    \label{fig:quantum-route}
\end{figure}

Let $A_w^{\mathrm{first}}$ be the set of feasible first links leaving $o_w$, and let $A_w^{\mathrm{last}}$ be the set of links entering $d_w$.
The augmented physical transition set is

\begin{equation}
\mathcal{T}_w^+
=
\{(s_w,a):a\in A_w^{\mathrm{first}}\}
\cup
\mathcal{T}_w
\cup
\{(a,g_w):a\in A_w^{\mathrm{last}}\},
\label{eq:augmented_transition_set}
\end{equation}

where $s_w$ and $g_w$ are the virtual origin and destination states, respectively. A feasible route, as illustrated in
Fig.~\ref{fig:quantum-route}, is an ordered sequence

\begin{equation}
r=
(s_w,a_1,a_2,\ldots,a_m,g_w),
\label{eq:route}
\end{equation}

such that all consecutive directed-link transitions belong to $\mathcal{T}_w^+$. Here, $m$ is the number of link traversals in the sequence, including repetitions.
Let $\mathcal{R}_w$ denote the set of feasible routes for OD pair $w$.

We separate the traveler's physical position from the traveler's latent cognitive state. The physical Hilbert space is

\begin{equation}
\mathcal{H}_{P,w}
=
\operatorname{span}
\left(
\{|s_w\rangle,|g_w\rangle\}
\cup
\{|a\rangle:a\in A_w\}
\right).
\label{eq:physical_hilbert_space}
\end{equation}

The cognitive Hilbert space is finite-dimensional

\begin{equation}
\mathcal{H}_{C,w}
\cong
\mathbb{C}^{n_{C,w}},
\label{eq:cognitive_hilbert_space}
\end{equation}

where $n_{C,w}$ is the number of latent cognitive modes. The physical and cognitive state space is

\begin{equation}
\mathcal{H}_w
=
\mathcal{H}_{P,w}
\otimes
\mathcal{H}_{C,w}.
\label{eq:joint_hilbert_space}
\end{equation}

For example, $|a\rangle\otimes|\chi\rangle$ means that the traveler occupies physical link $a$ while having cognitive state $|\chi\rangle$.
Let $I_{C,w}$ denote the identity operator on $\mathcal{H}_{C,w}$, and let $\mathcal{B}(\mathcal{H}_w)$ denote the space of linear operators on $\mathcal{H}_w$. The joint state is represented by a density matrix

\begin{equation}
\rho_w(t)\in\mathcal{B}(\mathcal{H}_w),
\qquad
\rho_w(t)\succeq0,
\qquad
\operatorname{Tr}_{P,C}[\rho_w(t)]=1,
\label{eq:density_matrix}
\end{equation}

where $X\succeq0$ means that operator $X$ is positive semidefinite and $\operatorname{Tr}_{P,C}$ denotes the trace over the physical and cognitive space.

Let $P_w(t)$ denote the traveler's physical state at time $t$. By the Born rule \citep{born1926quantenmechanik}, the probability of occupying physical state

\[
p\in\{s_w\}\cup A_w\cup\{g_w\}
\]

is

\begin{equation}
\Pr(P_w(t)=p)
=
\operatorname{Tr}_{P,C}
\left[
\left(
|p\rangle\langle p|
\otimes
I_{C,w}
\right)
\rho_w(t)
\right].
\label{eq:physical_state_probability}
\end{equation}

The initial joint state is

\begin{equation}
\rho_w(0)
=
|s_w\rangle\langle s_w|
\otimes
\rho_{C,w}^0,
\qquad
\rho_{C,w}^0\succeq0,
\qquad
\operatorname{Tr}_{C}[\rho_{C,w}^0]=1,
\label{eq:initial_state}
\end{equation}

where $\rho_{C,w}^0$ is the initial cognitive state and $\operatorname{Tr}_{C}$ denotes the trace over the cognitive space.

\subsection{Cognitive Hamiltonian and Directed Jump Operators}
\label{subsec:Hamiltonian}

For each physical state $p\in\{s_w\}\cup A_w$, let $H_{C,w}^{(p)}(x)$ be a Hermitian operator on $\mathcal{H}_{C,w}$. The joint Hamiltonian is position-controlled

\begin{equation}
H_w(x)
=
\sum_{p\in\{s_w\}\cup A_w}
|p\rangle\langle p|
\otimes
H_{C,w}^{(p)}(x),
\label{eq:controlled_cognitive_hamiltonian}
\end{equation}

with no Hamiltonian term acting on the absorbing destination. Therefore,

\begin{equation}
\left[
H_w(x),
|p\rangle\langle p|\otimes I_{C,w}
\right]
=0
\qquad
\text{for every physical state }p,
\label{eq:position_preservation}
\end{equation}

where $[X,Y]=XY-YX$ denotes the commutator. Equation \eqref{eq:position_preservation} guarantees that coherent evolution cannot move a traveler from one physical link to another. The Hamiltonian may change phases, amplitudes, and coherence within the cognitive register while the physical position remains fixed.

One possible parameterization in a cognitive basis
$\{|k\rangle_C\}_{k=1}^{n_{C,w}}$ is

\begin{align}
H_{C,w}^{(p)}(x)
=
&\sum_{k=1}^{n_{C,w}}
\epsilon_{k,w}^{(p)}(x)
|k\rangle_C\langle k|
\nonumber\\
&+
\sum_{1\leq k<\ell\leq n_{C,w}}
h_{k\ell,w}^{(p)}(x)
\left(
|k\rangle_C\langle\ell|
+
|\ell\rangle_C\langle k|
\right),
\label{eq:cognitive_hamiltonian_parameterization}
\end{align}

where $\epsilon_{k,w}^{(p)}(x)$ and $h_{k\ell,w}^{(p)}(x)$ are real-valued
coefficient functions. The diagonal coefficients represent cognitive
valuations, whereas the off-diagonal coefficients represent coherent
associations among latent decision modes. Travel time, turn cost,
information, and familiarity may enter these coefficients.

For physical state $p$, define its feasible next physical states by

\begin{equation}
\mathcal{B}_w(p)
=
\{b:(p,b)\in\mathcal{T}_w^+\}.
\label{eq:feasible_next_states}
\end{equation}

For each $b\in\mathcal{B}_w(p)$, let $E_{b\mid p,w}(x)$ be a positive
operator on the cognitive space satisfying

\begin{equation}
E_{b\mid p,w}(x)\succeq0,
\qquad
\sum_{b\in\mathcal{B}_w(p)}
E_{b\mid p,w}(x)
=
I_{C,w}.
\label{eq:povm_completeness}
\end{equation}

The collection

\[
\left\{
E_{b\mid p,w}(x)
\right\}_{b\in\mathcal{B}_w(p)}
\]

is a positive operator-valued measure (POVM) representing the conversion
of a cognitive state into a physical next-link decision
\citep{DaviesLewis1970}. A corresponding cognitive state-update operator
is

\begin{equation}
M_{b\mid p,w}(x)
=
U_{b\mid p,w}(x)
\sqrt{E_{b\mid p,w}(x)},
\label{eq:kraus_operator}
\end{equation}

where $U_{b\mid p,w}(x)$ is a unitary operator. Consequently,

\begin{equation}
\sum_{b\in\mathcal{B}_w(p)}
M_{b\mid p,w}^{\dagger}(x)
M_{b\mid p,w}(x)
=
I_{C,w},
\label{eq:kraus_completeness}
\end{equation}

where $X^\dagger$ denotes the conjugate transpose of $X$.

To connect the quantum decision instrument with observable route
attributes, define the classical local utility component for an internal
transition from $p=a\in A_w$ to $b\in\mathcal{B}_w(p)$ as

\begin{equation}
V_{b\mid p,w}(x)
=
-\beta_t t_b(x_b)
-\beta_{\mathrm{turn}}c_{pb}^{\mathrm{turn}}
+\beta_I I_{b,w}
+\beta_F F_{b,w}.
\label{eq:local_utility}
\end{equation}

Here, $c_{pb}^{\mathrm{turn}}$ is the turn cost associated with movement
from physical state $p$ to successor link $b$. The variables $I_{b,w}$ and
$F_{b,w}$ represent the information and familiarity attributes of link
$b$ for OD pair $w$. The parameters $\beta_t$,
$\beta_{\mathrm{turn}}$, $\beta_I$, and $\beta_F$ are the corresponding
utility coefficients.

At the virtual origin, $V_{b\mid s_w,w}(x)$ is defined using the attributes
of feasible first links or complete downstream alternatives. Let

\[
R_{b\mid p,w}
=
R_{b\mid p,w}^{\dagger}
\]

be a calibrated cognitive-response operator. Define the Hermitian
operator-valued score

\begin{equation}
Q_{b\mid p,w}(x)
=
V_{b\mid p,w}(x)I_{C,w}
+
\lambda_C R_{b\mid p,w},
\label{eq:operator_utility}
\end{equation}

where $\lambda_C\geq0$ controls the strength of state-dependent cognitive
effects. A normalized operator-softmax construction is

\begin{align}
S_{p,w}(x)
&=
\sum_{c\in\mathcal{B}_w(p)}
\exp[Q_{c\mid p,w}(x)],
\label{eq:operator_softmax_normalizer}\\
E_{b\mid p,w}(x)
&=
S_{p,w}^{-1/2}(x)
\exp[Q_{b\mid p,w}(x)]
S_{p,w}^{-1/2}(x).
\label{eq:operator_softmax}
\end{align}

Because each matrix exponential is positive definite, $S_{p,w}(x)$ is
positive definite and its inverse square root is well-defined.

For every feasible physical transition
$(p,b)\in\mathcal{T}_w^+$ with $b\neq g_w$, define the joint jump operator

\begin{equation}
L_{bp,w}(x)
=
\frac{1}{\sqrt{\tau_{p,w}(x)}}
|b\rangle\langle p|
\otimes
M_{b\mid p,w}(x),
\label{eq:joint_jump_operator}
\end{equation}

where $\tau_{p,w}(x)>0$ is the flow-dependent base time scale for leaving
physical state $p$. The corresponding baseline physical jump rate is

\[
\frac{1}{\tau_{p,w}(x)}.
\]

Because the dissipative term in the master equation is multiplied by
$\omega$, the effective jump rate is

\[
\frac{\omega}{\tau_{p,w}(x)}.
\]

For a physical link state $p=a$, the mean waiting time is therefore
$\tau_{a,w}(x)/\omega$. If $\tau_{a,w}(x)=t_a(x_a)$, this mean waiting time
equals the link travel time only when $\omega=1$. When $\omega<1$, physical
jumps are slower by a factor of $1/\omega$. Thus, under the present
parameterization, $\omega$ affects both the coherent--dissipative balance
and the physical progression rate.

\subsection{QSW and Marked-Route Probability}
\label{subsec:QSW and Pro}

For a destination-entering link $a\in A_w^{\mathrm{last}}$, destination
absorption is represented by

\begin{equation}
L_{g_w a,w}(x)
=
\frac{1}{\sqrt{\tau_{a,w}(x)}}
|g_w\rangle\langle a|
\otimes
I_{C,w}.
\label{eq:destination_jump}
\end{equation}

No jump or Hamiltonian term leaves the destination state. Hence,
$|g_w\rangle$ is physically absorbing. For a fixed trial link-flow vector $x$, the joint state evolves over the internal route-choice time $t$ according to

\begin{align}
\frac{d\rho_w(t)}{dt}
&=
-i(1-\omega)
[H_w(x),\rho_w(t)]
+
\omega
\sum_{(p,b)\in\mathcal{T}_w^+}
\mathcal{D}[L_{bp,w}(x)]\rho_w(t),
\label{eq:qsw_master_equation}\\
\mathcal{D}[L]\rho
&=
L\rho L^{\dagger}
-\frac{1}{2}
\left(
L^{\dagger}L\rho
+
\rho L^{\dagger}L
\right),
\label{eq:lindblad_dissipator}
\end{align}

where $i$ is the imaginary unit, $\mathcal{D}[L]$ is the Lindblad dissipator, and $0<\omega\leq1$ is the QSW mixing parameter controlling the relative weights of coherent and dissipative evolution.

Equation \eqref{eq:qsw_master_equation} follows the QSW framework of \citet{Whitfield2010}, and the dissipative form follows \citet{Gorini1976} and \citet{Lindblad1976}. The value $\omega=1$ removes the coherent term. Under the present boundary construction, $\omega=0$ is not an admissible route assignment because the jump operators generate physical movement.

The jump flux associated with physical decision $p\rightarrow b$ is

\begin{equation}
\phi_{bp,w}(t\mid x)
=
\omega
\operatorname{Tr}_{P,C}
\left[
L_{bp,w}(x)
\rho_w(t)
L_{bp,w}^{\dagger}(x)
\right].
\label{eq:jump_flux}
\end{equation}

Every physical position change is therefore associated with a labeled jump channel. Coherent evolution can affect the cognitive state and, through the POVM, the probabilities of subsequent physical choices, but it cannot replace or bypass a physical jump.

The QSW state equation gives state probabilities but does not by itself define the probability of an observed complete route. Route probabilities are therefore defined through a marked quantum-jump trajectory representation of the Lindblad dynamics. Quantum-jump trajectory methods are standard tools for unraveling Lindblad master equations
\citep{Molmer1993, PlenioKnight1998}.

For route $r=(s_w,a_1,\ldots,a_m,g_w)$, define the jump superoperator

\begin{equation}
\mathcal{J}_{bp,w}(x)[\rho]
=
\omega
L_{bp,w}(x)
\rho
L_{bp,w}^{\dagger}(x).
\label{eq:jump_superoperator}
\end{equation}

Equivalently, define the effective marked operator as

\begin{equation}
\overline{L}_{bp,w}(x)
=
\sqrt{\omega}L_{bp,w}(x).
\end{equation}

The no-jump generator is

\begin{align}
\widetilde{\mathcal{L}}_w(x)[\rho]
=
&-i(1-\omega)
[H_w(x),\rho]
\nonumber\\
&-
\frac{\omega}{2}
\sum_{(p,b)\in\mathcal{T}_w^+}
\left(
L_{bp,w}^{\dagger}(x)L_{bp,w}(x)\rho
+
\rho L_{bp,w}^{\dagger}(x)L_{bp,w}(x)
\right).
\label{eq:no_jump_generator}
\end{align}

Let $T_w>0$ denote the finite horizon of the internal QSW route-choice process for OD pair $w$. This horizon is distinct from the assignment period used to define OD demands and link flows. For route

\[
r=(s_w,a_1,\ldots,a_m,g_w),
\]

let

\begin{equation}
\mathbf{t}
=
(t_1,\ldots,t_{m+1})
\end{equation}

denote the vector of ordered jump times satisfying

\begin{equation}
0<t_1<\cdots<t_{m+1}<T_w.
\label{eq:jump_times}
\end{equation}

Write $y_0=s_w$, $y_j=a_j$ for $1\leq j\leq m$, and
$y_{m+1}=g_w$. Define

\begin{equation}
\Delta t_1=t_1,
\qquad
\Delta t_j=t_j-t_{j-1},
\quad
2\leq j\leq m+1,
\qquad
\Delta t_{m+2}=T_w-t_{m+1}.
\end{equation}

Let $\Theta$ collect the QSW behavioral and dynamic parameters specified
below. Following the fixed-horizon jump-record formulation of \cite{landi2024current}, we identify each jump label with a directed network transition. The joint density of route $r$ and its ordered jump time $\mathbf{t}$ is given by

\begin{align}
p_w(r,\mathbf{t}\mid x;\Theta)
=
\operatorname{Tr}_{P,C}
\Big[
&e^{\widetilde{\mathcal{L}}_w(x)\Delta t_{m+2}}
\mathcal{J}_{y_{m+1}y_m,w}(x)
e^{\widetilde{\mathcal{L}}_w(x)\Delta t_{m+1}}
\cdots
\nonumber\\
&\cdots
\mathcal{J}_{y_2y_1,w}(x)
e^{\widetilde{\mathcal{L}}_w(x)\Delta t_2}
\mathcal{J}_{y_1y_0,w}(x)
e^{\widetilde{\mathcal{L}}_w(x)\Delta t_1}
\rho_w(0)
\Big],
\label{eq:route_record_density}
\end{align}

where every exponential denotes a no-jump superoperator propagator. The
raw probability of observing the complete route record by horizon $T_w$
is

\begin{equation}
W_{wr}(T_w\mid x;\Theta)
=
\int_{0<t_1<\cdots<t_{m+1}<T_w}
p_w(r,\mathbf{t}\mid x;\Theta)
\,d\mathbf{t}.
\label{eq:raw_route_weight}
\end{equation}

The total probability of reaching the destination by horizon $T_w$ is

\begin{equation}
\mathsf{A}_w(T_w\mid x;\Theta)
=
\operatorname{Tr}_{P,C}
\left[
\left(
|g_w\rangle\langle g_w|
\otimes
I_{C,w}
\right)
\rho_w(T_w)
\right].
\label{eq:destination_probability}
\end{equation}

Because every physical movement is generated by a marked Lindblad jump,
every destination-reaching realization has a complete ordered physical
route record. Therefore,

\begin{equation}
\sum_{r\in\mathcal{R}_w}
W_{wr}(T_w\mid x;\Theta)
=
\mathsf{A}_w(T_w\mid x;\Theta).
\label{eq:route_weight_sum}
\end{equation}

Provided that $\mathsf{A}_w(T_w\mid x;\Theta)>0$, the conditional
route-choice probability is

\begin{equation}
P_{wr}^{\mathrm{QSW}}(x;\Theta,T_w)
=
\frac{
W_{wr}(T_w\mid x;\Theta)
}{
\mathsf{A}_w(T_w\mid x;\Theta)
}.
\label{eq:qsw_route_probability}
\end{equation}

This normalization conditions route choice on arrival at the destination
by $T_w$. The probability in \eqref{eq:qsw_route_probability} is therefore
a distribution over complete destination-reaching routes rather than over
all trajectories generated before the observation horizon.

The model parameter set is summarized as

\begin{equation}
\Theta
=
\left\{
\omega,
n_{C,w},
\rho_{C,w}^0,
\vartheta_H,
\beta_t,
\beta_{\mathrm{turn}},
\beta_I,
\beta_F,
\lambda_C,
\{R_{b\mid p,w}\},
\{U_{b\mid p,w}(\cdot)\},
\{\tau_{p,w}(\cdot)\}
\right\},
\label{eq:parameter_set}
\end{equation}

where $\vartheta_H$ denotes the collection of parameters in the cognitive
Hamiltonian. OD-specific quantities in $\Theta$ are understood to be
included for every $w\in\mathcal{W}$.

\subsection{QSW User Equilibrium}
\label{subsec:QSW-UE}

Define the link--route traversal count as
\begin{equation}
\delta_{ar}
=
\sum_{j=1}^{m(r)}
\mathbf{1}\{a_j=a\},
\qquad a\in A,\quad r\in\mathcal R_w,
\label{eq:link_route_indicator}
\end{equation}
where $\mathbf{1}\{\cdot\}$ is the indicator function and $m(r)$ is the number of link traversals in route $r$.
Thus, $\delta_{ar}$ counts how many times route $r$ traverses link $a$. It reduces to a binary incidence indicator when route $r$ contains no repeated links.

Given OD demand $q_w$, the flow assigned to route $r\in\mathcal{R}_w$ is

\begin{equation}
f_{wr}
=
q_w
P_{wr}^{\mathrm{QSW}}(x;\Theta,T_w).
\label{eq:path_flow}
\end{equation}

Let

\begin{equation}
\mathbf{T}
=
(T_w)_{w\in\mathcal{W}}
\end{equation}

collect the OD-specific observation horizons. The physical link flow induced by the QSW route probabilities is

\begin{equation}
\widetilde{x}_a(x;\Theta,\mathbf{T})
=
\sum_{w\in\mathcal{W}}
\sum_{r\in\mathcal{R}_w}
\delta_{ar}
q_w
P_{wr}^{\mathrm{QSW}}(x;\Theta,T_w).
\label{eq:qsw_loading}
\end{equation}

A QSW user equilibrium is a physical link-flow vector $x^\star$ satisfying

\begin{equation}
x_a^\star
=
\sum_{w\in\mathcal{W}}
\sum_{r\in\mathcal{R}_w}
\delta_{ar}
q_w
P_{wr}^{\mathrm{QSW}}(x^\star;\Theta,T_w),
\qquad
\forall a\in A.
\label{eq:qsw_sue}
\end{equation}

Equivalently, the equilibrium is a fixed point \citep{cantarella1997general} of the QSW network-loading mapping

\begin{equation}
x^\star
=
\widetilde{x}(x^\star;\Theta,\mathbf{T}).
\label{eq:qsw_fixed_point}
\end{equation}

At equilibrium, physical link flows determine congestion-dependent travel times. Travel times and behavioral attributes determine the cognitive Hamiltonian and the quantum decision instrument. The joint QSW dynamics then determine complete marked-route probabilities, and network loading reproduces the physical link flows that generated the congestion conditions. The feedback structure is

\begin{equation}
x
\rightarrow
t(x)
\rightarrow
\left\{
H_w(x),
E_{b\mid p,w}(x),
M_{b\mid p,w}(x),
L_{bp,w}(x)
\right\}
\rightarrow
W_{wr}(T_w\mid x;\Theta)
\rightarrow
P_{wr}^{\mathrm{QSW}}(x;\Theta,T_w)
\rightarrow
f_{wr}
\rightarrow
x.
\label{eq:feedback_structure}
\end{equation}

The QSW process serves as a route-choice mechanism within a static assignment model. Its finite-horizon route probabilities are conditioned on destination arrival and then used to allocate the full OD demand. Consequently, \(f_{wr}\) represents assigned route flow. The quantity \(\mathsf A_w\) measures completion probability within the auxiliary QSW process.

\section{Experiment}
\label{sec:Experiment}
In this numerical experiment, we show a demo network with one O-D pair, five intersections (nodes), and eight direct links (edges). We compare the traditional logit stochastic user equilibrium with our proposed quantum stochastic walk user equilibrium (QSW-UE). We analyze the route flows obtained from two different user equilibrium models. By comparing QSW-UE with classical user equilibrium theory, we aim to gain new insights into route-choice behavior under quantum stochastic walk dynamics.

\subsection{Network and assumptions}
The test network contains five nodes and eight directed links:
\[
N=\{O,A,B,C,D\},
\]
\[
A=\{OA,OB,OC,AB,BC,AD,BD,CD\}.
\]
There is one OD pair, \(O-D\), with a demand of 1,000 vehicles per analysis period. The six feasible acyclic routes are
\[
\begin{aligned}
r_1&=O-A-D,             &r_2&=O-A-B-D,\\
r_3&=O-A-B-C-D,         &r_4&=O-B-D,\\
r_5&=O-B-C-D,           &r_6&=O-C-D.
\end{aligned}
\]

\begin{figure*}[htbp]
\centering

\begin{minipage}[t]{0.47\textwidth}
    \centering
    \vspace{0pt}
    \includegraphics[width=\linewidth]{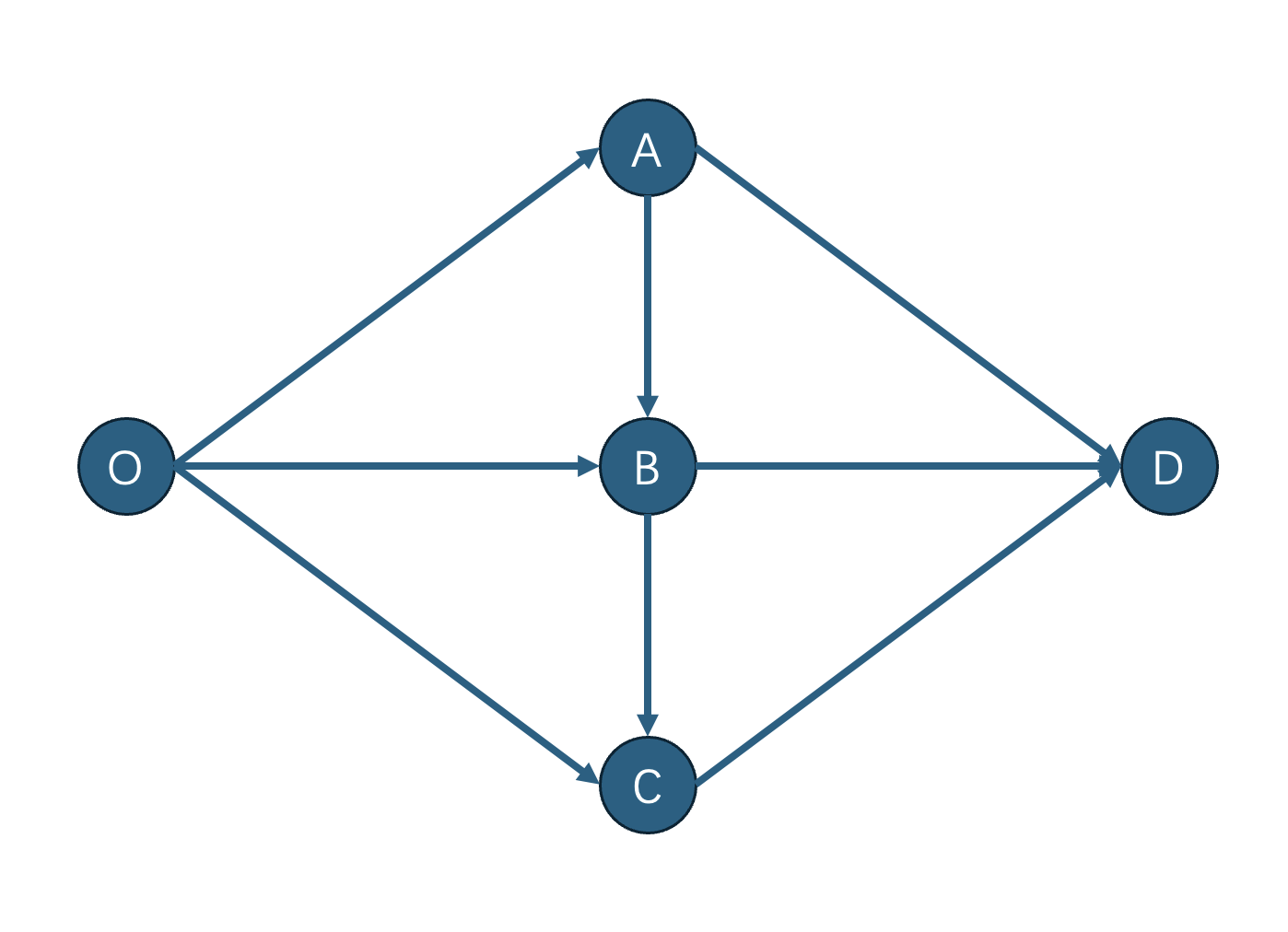}
    \captionof{figure}{Demo network}
    \label{fig:test-network}
\end{minipage}
\hfill
\begin{minipage}[t]{0.47\textwidth}
    \centering
    \vspace{0pt}
    \captionof{table}{Link data used in the experiment.}
    \label{tab:link-data}
    \begin{tabular}{lcc}
        \toprule
        Link & Free-flow time \(t_a^0\) & Capacity \(C_a\) \\
        \midrule
        \(OA\) & 3.5 & 700 \\
        \(OB\) & 4.0 & 650 \\
        \(OC\) & 5.5 & 600 \\
        \(AB\) & 2.0 & 450 \\
        \(BC\) & 2.0 & 450 \\
        \(AD\) & 5.0 & 550 \\
        \(BD\) & 4.0 & 600 \\
        \(CD\) & 3.0 & 650 \\
        \bottomrule
    \end{tabular}
\end{minipage}

\end{figure*}

The network is shown in Fig.~\ref{fig:test-network}.

The experiment uses continuous traffic flows. All travelers have the same parameters and observe the same travel times. Link cost is travel time only. Tolls, monetary cost, turn cost, information, and familiarity are not included. Link travel time is calculated using BPR function in ~\eqref{eq:bpr}, with $\alpha_a = 0.15$, $\gamma_a = 4$:
\[
t_a(x_a)=t_a^0
\left[
1+0.15\left(\frac{x_a}{C_a}\right)^4
\right].
\]
The synthetic link data are given in Table~\ref{tab:link-data}. The time unit can be interpreted as minutes. Capacity and flow are measured in vehicles per analysis period.

Thus, the directed-link state space for QSW-UE is
\begin{equation}
\mathcal H=\operatorname{span}\{|s\rangle,|OA\rangle,|OB\rangle,
|OC\rangle,|AD\rangle,|BD\rangle,|CD\rangle,|AB\rangle,|BC\rangle,
|g\rangle\}.
\end{equation}
The initial state is $\rho(0)=|s\rangle\langle s|$, and $|g\rangle$ is an absorbing destination state. The decision horizon is fixed at $T=50$. For both models, we set the convergence threshold to $10^{-7}$.

\subsection{Model settings}

The OD index is omitted. Both models use $q=1000$ and $\beta_t=0.65$, with $\beta_{\mathrm{turn}}=\beta_I=\beta_F=0$. Route travel time is $C_r(x)=\sum_{a\in A}\delta_{ar}t_a(x_a)$.

\paragraph{Fisk Logit SUE}
The benchmark assigns route probabilities and flows as
\begin{equation}
P_r^{\mathrm{Logit}}(x)
=\frac{\exp[-\beta_t C_r(x)]}
{\sum_{k\in\mathcal R}\exp[-\beta_t C_k(x)]},
\qquad f_r=qP_r^{\mathrm{Logit}}(x).
\label{eq:case_logit_probability}
\end{equation}
The equivalent Fisk convex program \citep{Fisk1980,Sheffi1985} is solved by SLSQP with an analytical gradient and a solver tolerance of $10^{-7}$.

\paragraph{QSW states and parameters}
The joint state space and initial state are
\begin{equation}
\mathcal H=\mathcal H_P\otimes\mathbb C^3,
\qquad
\rho(0)=|s\rangle\langle s|\otimes\rho_C^0,
\qquad \rho_C^0=I_C/3.
\label{eq:case_initial_cognitive_state}
\end{equation}
The destination $g$ is absorbing. We use $\omega=0.5$ in \eqref{eq:qsw_master_equation}, $\lambda_C=1$, $\eta_t=0.14$, $U_{b\mid p}=I_C$, and $T=50$. The departure time scales are $\tau_s=1$ and $\tau_a=t_a(x_a)$. Hence, the mean link-state holding time is $t_a(x_a)/\omega=2t_a(x_a)$.

\paragraph{Local choice operators}
The ordered physical successors are $(OA,OB,OC)$ at $s$, $(AB,AD)$ at $OA$, and $(BC,BD)$ at $OB$ and $AB$.
The cognitive basis is shared across states. For successor $b_j$,
\begin{equation}
R_{b_j\mid p}=|j\rangle_C\langle j|,
\qquad j=1,\ldots,d_p,
\label{eq:case_response_projectors}
\end{equation}
where $d_p$ is the number of physical successors.

For a first link $b$, let $\mathcal R_b$ contain the enumerated routes
starting with $b$. Its inclusive cost, including the first link, is
\begin{equation}
c_{b\mid s}(x)
=-\frac{1}{\beta_t}
\log\sum_{r\in\mathcal R_b}\exp[-\beta_t C_r(x)].
\label{eq:case_origin_inclusive_cost}
\end{equation}
The local utilities are
\begin{equation}
V_{b\mid p}(x)=
\begin{cases}
-\beta_t c_{b\mid s}(x), & p=s,\\
-\beta_t t_b(x_b), & p\in A,\ b\in A.
\end{cases}
\label{eq:case_local_utilities}
\end{equation}
With $Q_{b_j\mid p}=V_{b_j\mid p}I_C+\lambda_C R_{b_j\mid p}$,
the POVM effects are diagonal:
\begin{equation}
[E_{b_j\mid p}]_{kk}
=\frac{\exp[V_{b_j\mid p}+\lambda_C\mathbf1_{\{k=j\}}]}
{\sum_{\ell=1}^{d_p}
\exp[V_{b_\ell\mid p}+\lambda_C\mathbf1_{\{k=\ell\}}]},
\qquad k=1,2,3.
\label{eq:case_diagonal_povm}
\end{equation}
The update operator is $M_{b\mid p}=\sqrt{E_{b\mid p}}$.
When $d_p=2$, the third-mode entries reduce to scalar Logit probabilities
over the two successors; there is no third physical outcome.
A single successor has $E=M=I_C$, including destination absorption.

\paragraph{Cognitive Hamiltonians}
At states with two or three physical successors, active-mode costs are
$c_k^{(s)}=c_{b_k\mid s}$ at the origin and
$c_k^{(p)}=t_{b_k}(x_{b_k})$ at internal states. Their attractiveness is
\begin{equation}
\zeta_k^{(p)}=\exp[-\eta_t c_k^{(p)}],
\qquad k=1,\ldots,d_p.
\label{eq:case_mode_attractiveness}
\end{equation}
For $d_p=2$, the auxiliary third mode is defined by
\begin{equation}
c_3^{(p)}=\frac{c_1^{(p)}+c_2^{(p)}}{2},
\qquad
\zeta_3^{(p)}=\frac{\zeta_1^{(p)}+\zeta_2^{(p)}}{2}.
\label{eq:case_auxiliary_mode}
\end{equation}
The cost and attractiveness are averaged separately. The auxiliary mode enters the Hamiltonian but adds no alternative to the POVM.

The Hamiltonian entries are
\begin{equation}
H_{C,kk}^{(p)}=-\eta_t c_k^{(p)},\qquad
H_{C,k\ell}^{(p)}
=\sqrt{\zeta_k^{(p)}\zeta_\ell^{(p)}},
\quad k\neq\ell.
\end{equation}
The Hamiltonian is zero at states with only one successor and at the absorbing destination.

\paragraph{Numerical computation}
Route weights $W_r(T)$ are computed from a block matrix combining no-jump evolution and ordered route jumps.
We evaluate its exponential at $T=50$ using \texttt{scipy.sparse.linalg.expm\_multiply}, without explicit integration over jump times \citep{AlMohyHigham2011}. The summed route weights are checked against the independently computed destination probability with a relative tolerance of $2\times10^{-9}$. The outer flow iteration uses relaxation $0.15$.

\subsection{Comparison Results}
\begin{figure}[htbp]
    \centering
    \includegraphics[width=0.8\textwidth]{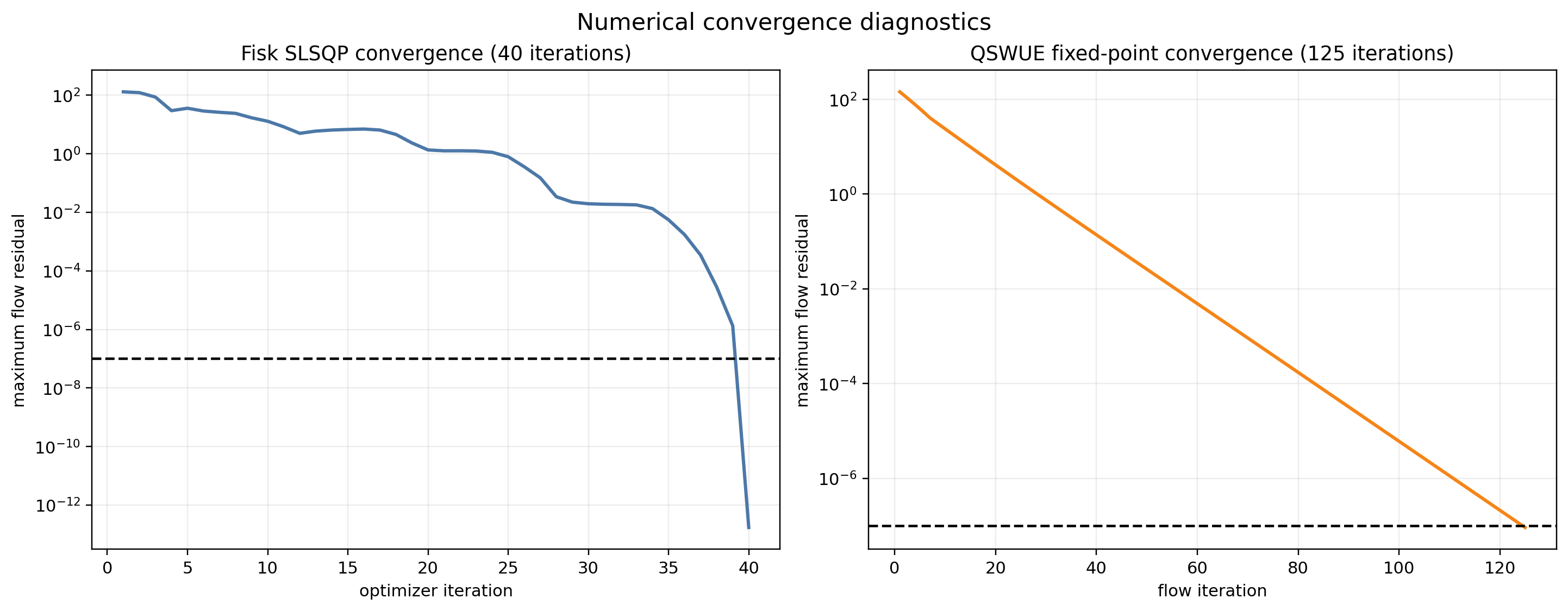}
    \caption{Convergence of the Logit Stochastic UE and QSW-UE model.}
    \label{fig:fisk_qsw_convergence}
\end{figure}

After 40 and 125 iterations, the two algorithms achieve the universal convergence threshold, as shown in Fig~\ref{fig:fisk_qsw_convergence}.

\begin{figure}[htbp]
    \centering
    \includegraphics[width=\textwidth]{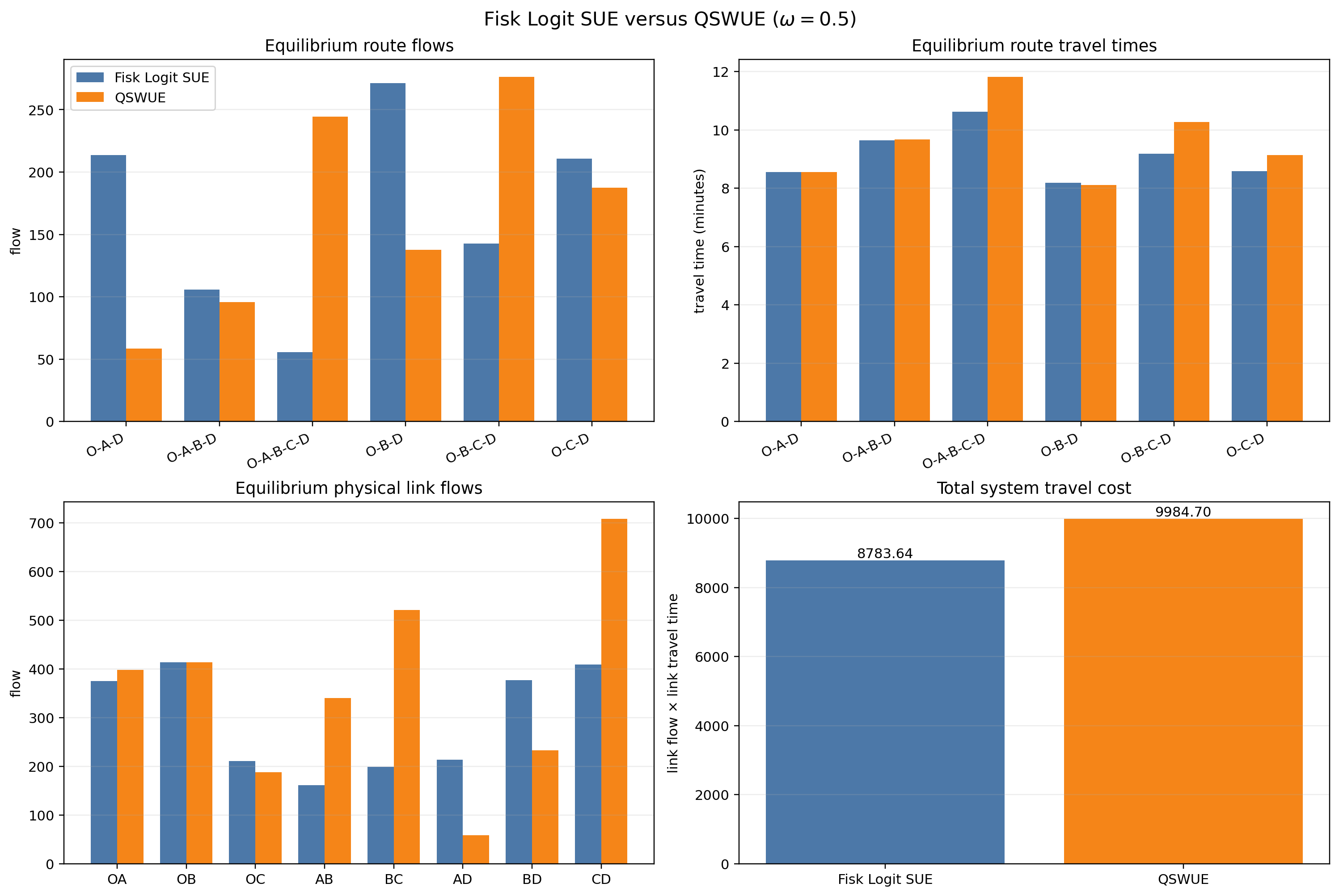}
    \caption{Comparison of the Fisk Logit SUE and QSW-UE with
    $\omega=0.5$: equilibrium route flows, route travel-time costs,
    equilibrium link flows, and total system travel cost.}
    \label{fig:fisk_qsw_comparison}
\end{figure}

Figure~\ref{fig:fisk_qsw_comparison} compares the equilibrium results obtained from the Fisk Logit SUE and the QSW-UE model with $\omega=0.5$. The upper-left panel shows that the two models produce clearly different route-flow patterns. The Fisk model assigns more vehicles to O--A--D, O--A--B--D, and O--B--D, whereas QSW-UE assigns more vehicles to routes passing through node C, especially O--B--C--D and O--A--B--C--D. The upper-right panel presents the corresponding route travel-time costs. Because QSW-UE shifts more traffic toward the C-related routes, the costs of O--A--B--C--D, O--B--C--D, and O--C--D are significantly higher under QSW-UE. In contrast, the reduced use of O--A--D and O--B--D results in slightly lower costs on these routes.

\begin{figure}[htbp]
    \centering

    \begin{subfigure}[t]{0.49\textwidth}
        \centering
        \includegraphics[width=\linewidth]{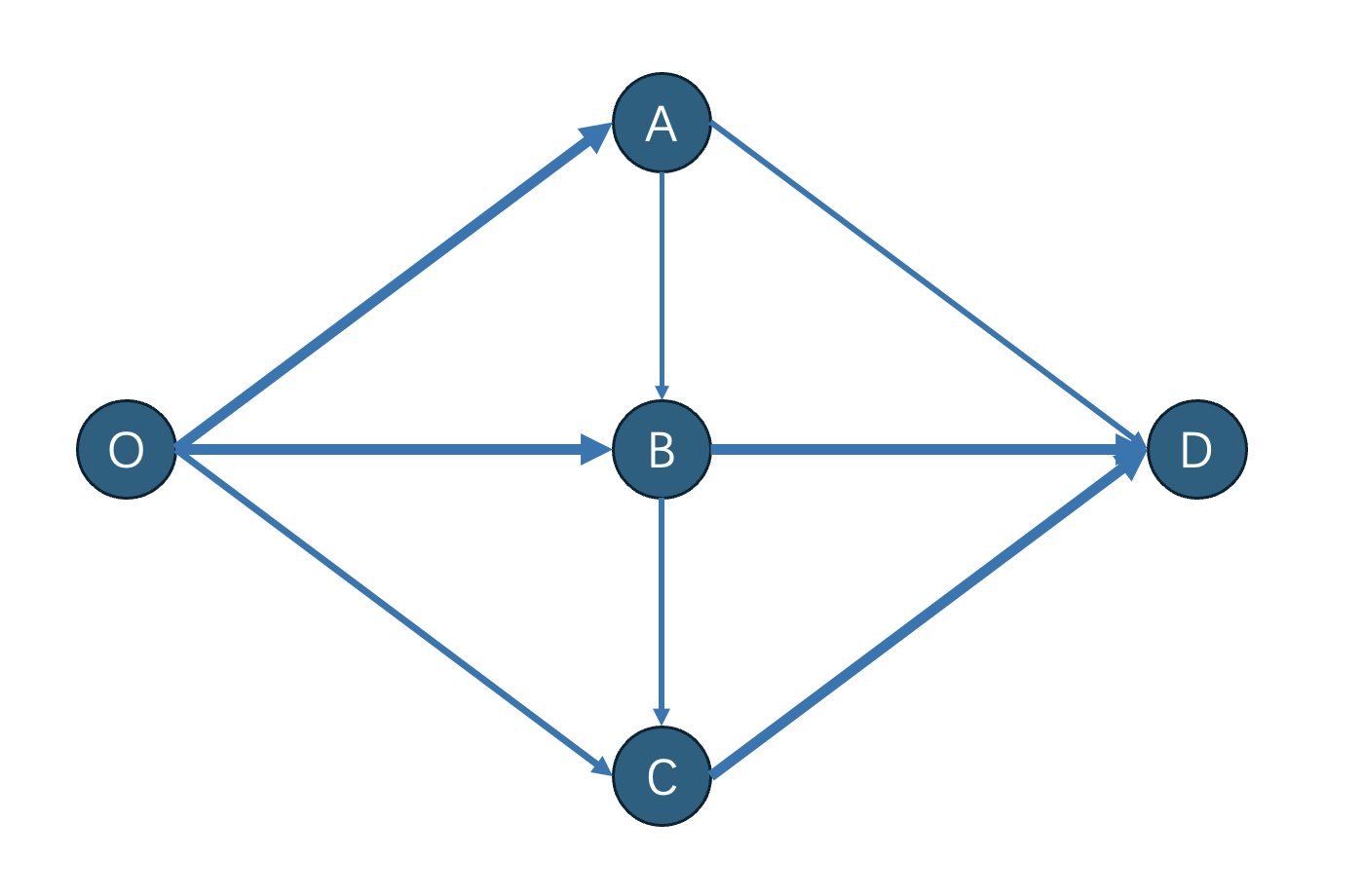}
        \caption{Equilibrium link flows obtained from the
        Fisk Logit SUE.}
        \label{fig:weighted_link_logit}
    \end{subfigure}
    \hfill
    \begin{subfigure}[t]{0.49\textwidth}
        \centering
        \includegraphics[width=\linewidth]{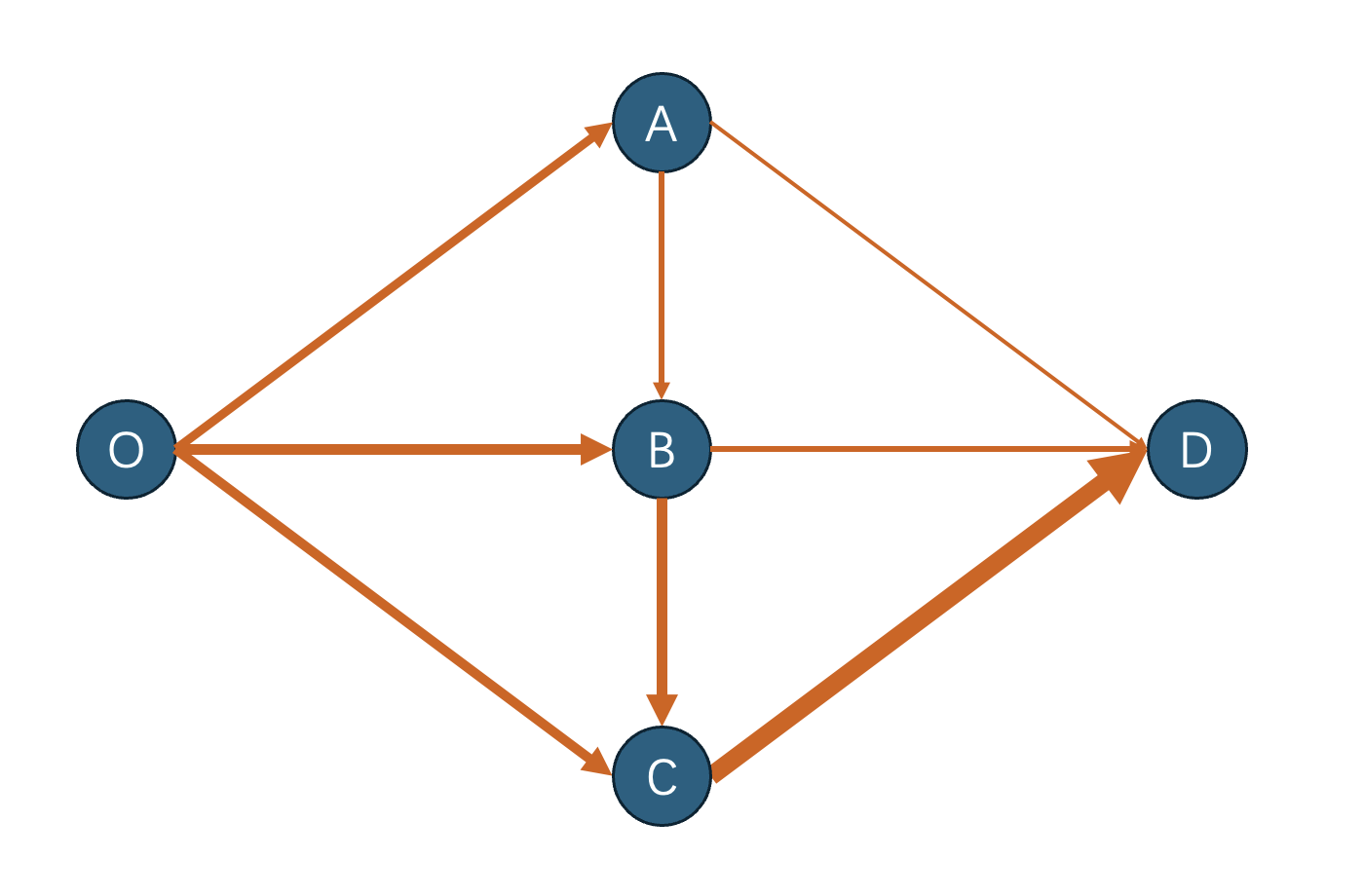}
        \caption{Equilibrium link flows obtained from QSW-UE
        with $\omega=0.5$.}
        \label{fig:weighted_link_QSW-UE}
    \end{subfigure}

    \caption{Comparison of the equilibrium link-flow patterns by the Fisk Logit SUE and QSW-UE. Arrow width is proportional to the equilibrium flow on each directed link.}
    \label{fig:weighted_link_flow_comparison}
\end{figure}

The lower-left panel shows that the route-flow changes are also reflected in the link flows. Under QSW-UE, the flows on AB, BC, and particularly CD increase, while the flows on OC, AD, and BD decrease.
Figure~\ref{fig:weighted_link_flow_comparison} compares the spatial distribution of the equilibrium link flows obtained from the Fisk Logit SUE and QSW-UE with $\omega=0.5$. The Fisk Logit SUE produces a relatively balanced flow distribution across the upper, middle, and lower parts of the network. In comparison, QSW-UE shifts a substantial amount of traffic toward node C.

As shown in the lower-right panel, the total system travel cost is 8783.64 for the Fisk Logit SUE and 9984.70 for QSW-UE. These results show that the mixed coherent--dissipative route-choice mechanism produces a substantially different equilibrium distribution from the classical Logit model and directs more traffic toward the C--D part of the network.

\begin{table}[htbp]
\centering
\caption{Comparison of equilibrium link flows and travel times between the Fisk Logit and QSW-UE models.}
\label{tab:link_results_comparison}
\begin{threeparttable}
\begin{tabular}{lrrrrr}
\toprule
Link & Fisk flow & Fisk time & QSW-UE flow & QSW-UE time & $\Delta$ flow \\
\midrule
$O$--$A$ & 375.189 & 3.543 & 398.397 & 3.555 &  23.208 \\
$O$--$B$ & 414.217 & 4.099 & 414.010 & 4.099 &  -0.207 \\
$O$--$C$ & 210.594 & 5.513 & 187.593 & 5.508 & -23.002 \\
$A$--$B$ & 161.469 & 2.005 & 340.074 & 2.098 & 178.605 \\
$B$--$C$ & 198.453 & 2.011 & 520.804 & 2.538 & 322.351 \\
$A$--$D$ & 213.720 & 5.017 &  58.323 & 5.000 & -155.397 \\
$B$--$D$ & 377.233 & 4.094 & 233.280 & 4.014 & -143.953 \\
$C$--$D$ & 409.047 & 3.071 & 708.397 & 3.635 & 299.350 \\
\bottomrule
\end{tabular}
\begin{tablenotes}[flushleft]
\footnotesize
\item Notes: $\Delta$ flow is calculated as QSW-UE flow minus Fisk flow. Values are rounded to three decimal places.
\end{tablenotes}
\end{threeparttable}
\end{table}

\begin{table*}[htbp]
\centering
\caption{Comparison of equilibrium route probabilities, flows, and costs between the Fisk Logit and QSW-UE models.}
\label{tab:route_results_comparison}
\begin{threeparttable}
\resizebox{\textwidth}{!}{%
\begin{tabular}{lrrrrrrrr}
\toprule
Route & Fisk prob. & Fisk flow & Fisk cost & QSW-UE prob. & QSW-UE flow & QSW-UE cost & QSW raw mass & $\Delta$ flow \\
\midrule
$O$--$A$--$D$       & 0.214 & 213.720 &  8.560 & 0.058 &  58.323 &  8.555 & 0.0564 & -155.397 \\
$O$--$A$--$B$--$D$ & 0.106 & 105.806 &  9.642 & 0.096 &  95.762 &  9.667 & 0.0926 &  -10.044 \\
$O$--$A$--$B$--$C$--$D$ & 0.056 &  55.662 & 10.630 & 0.244 & 244.312 & 11.826 & 0.2363 & 188.649 \\
$O$--$B$--$D$       & 0.271 & 271.426 &  8.193 & 0.138 & 137.517 &  8.112 & 0.1330 & -133.909 \\
$O$--$B$--$C$--$D$ & 0.143 & 142.791 &  9.181 & 0.277 & 276.493 & 10.272 & 0.2674 & 133.702 \\
$O$--$C$--$D$       & 0.211 & 210.594 &  8.583 & 0.188 & 187.593 &  9.143 & 0.1814 & -23.002 \\
\midrule
Total & 1.0000 & 1000.000 & -- & 1.0000 & 1000.000 & -- & 0.9672 & 0.000 \\
\bottomrule
\end{tabular}%
}
\begin{tablenotes}[flushleft]
\footnotesize
\item Notes: $\Delta$ flow is QSW-UE flow minus Fisk flow. Values are rounded to three decimal places.
\end{tablenotes}
\end{threeparttable}
\end{table*}

Table~\ref{tab:link_results_comparison} shows that the QSW-UE produces a clear shift from direct destination links to longer routes through intermediate nodes. Compared with the Fisk Logit model, the flows on links A--D and B--D decrease by $155.397$ and $143.953$, respectively, whereas the flows on A--B, B--C, and C--D increase substantially. The largest increase occurs on B--C, where the flow rises by $322.351$. This redistribution also increases the travel times on B--C and C--D from $2.011$ to $2.538$ minutes and from $3.071$ to $3.635$ minutes, respectively. Thus, the QSW-UE concentrates more travelers on multiple link routes passing through node C, producing a markedly different congestion pattern from the Fisk Logit equilibrium.

Table~\ref{tab:route_results_comparison} reveals an important difference in the relationship between route cost and route flow. Under the Fisk Logit SUE, the ordering of the route flows is fully consistent with the ordering of the route costs. For example, O--B--D has the lowest cost and receives the highest flow, whereas O--A--B--C--D has the highest cost and receives the lowest flow. This pattern is expected because the Fisk model assigns route demand directly through the Logit function of the route costs. In contrast, the QSW-UE flows are not monotonically ordered by cost. O--B--C--D receives the highest QSW-UE flow even though its cost is higher than those of O--B--D and O--A--D. Similarly, O--B--C--D receives more flow than O--B--D despite having a considerably higher cost.

\subsection{QSW-UE Results}
\subsubsection{Probability Accounting and Numerical Convergence}
\label{subsec:QSW-UE_probability_convergence}

\begin{figure*}[htbp]
\centering
\includegraphics[width=\textwidth]{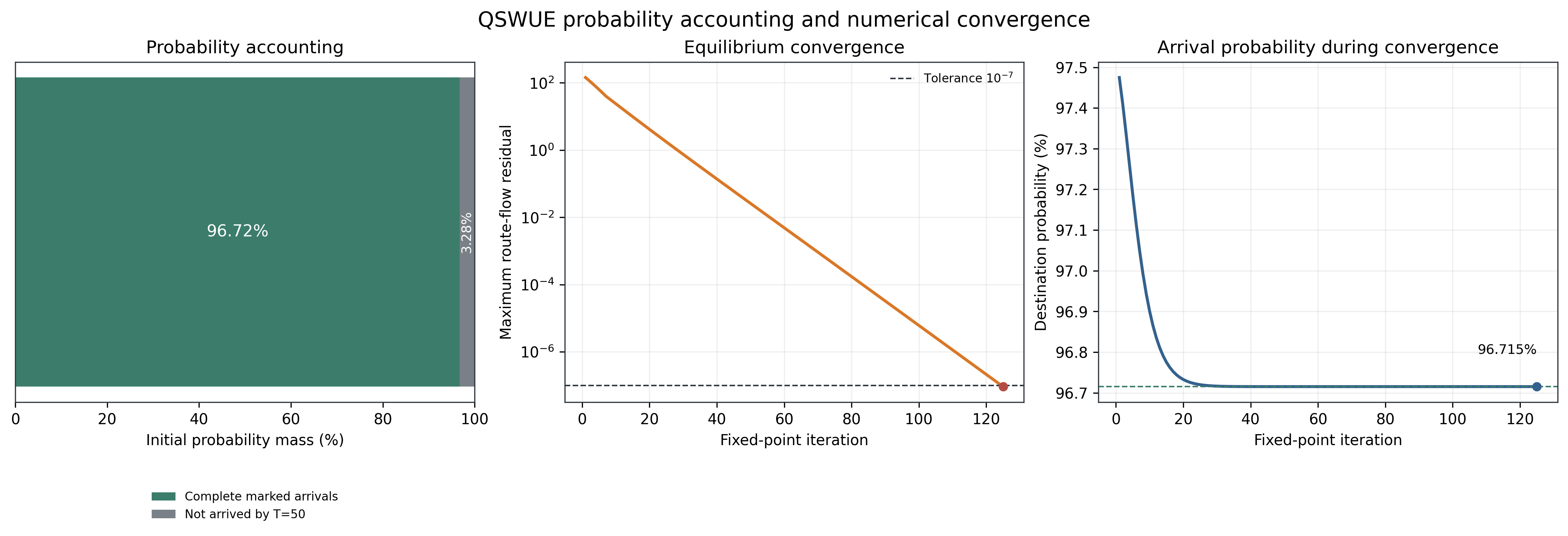}
\caption{Probability accounting, fixed-point convergence, and destination-arrival probability for QSW-UE.}
\label{fig:QSW-UE-accounting-convergence}
\end{figure*}

Figure~\ref{fig:QSW-UE-accounting-convergence} reports the probability accounting and numerical convergence of the QSW-UE model with $\omega=0.5$ and decision horizon $T=50$.

The left panel divides the initial probability mass into complete marked arrivals and travelers who have not reached the destination by $T=50$. The destination-arrival probability is
\begin{equation}
P_G(T)
=
\operatorname{Tr}_{P,C}
\left[
\left(
|g\rangle\langle g|\otimes I_C
\right)\rho(T)
\right]
=
0.9671527522.
\label{eq:QSW-UE_destination_probability_result}
\end{equation}
Therefore, $96.715\%$ of the initial probability mass reaches the destination within the decision horizon, while
\begin{equation}
1-P_G(T)
=
0.0328472478
\label{eq:QSW-UE_unfinished_probability}
\end{equation}
remains in the network at $T=50$.

Because every physical movement is generated by a marked Lindblad jump, each destination arrival has a complete ordered physical route record. Numerically, the sum of the six complete-route weights is
\begin{equation}
\sum_{r\in\mathcal R}W_r(T)
=
0.9671527522.
\label{eq:QSW-UE_complete_record_mass_result}
\end{equation}
This is equal to the independently calculated destination probability. The route-accounting residual is
\begin{equation}
\varepsilon_{\mathrm{record}}
=
\left|
P_G(T)
-
\sum_{r\in\mathcal R}W_r(T)
\right|
=
4.44\times10^{-16}.
\label{eq:QSW-UE_record_accounting_residual}
\end{equation}
Hence, the marked-route coverage of the destination population is
\begin{equation}
\kappa(T)
=
\frac{\sum_{r\in\mathcal R}W_r(T)}
{P_G(T)}
=
1.000000.
\label{eq:QSW-UE_complete_record_coverage_result}
\end{equation}
The remaining $3.285\%$ does not represent destination arrivals with missing route records. It represents travelers who have not completed all required physical jumps by the finite horizon. In real-world transportation networks, this can be interpreted as a vehicle failing to complete its route from origin to destination. Specific situations may include vehicle breakdown, traffic accidents, or changes to the destination.

The middle panel presents the convergence of the outer QSW-UE fixed-point iteration, same as the right panel in Fig~\ref{fig:fisk_qsw_convergence}. At iteration $k$, the maximum route-flow residual is defined as
\begin{equation}
R^{(k)}
=
\max_{r\in\mathcal R}
\left|
qP_r^{\mathrm{QSW}}\bigl(x^{(k)};\Theta,T\bigr)
-
f_r^{(k)}
\right|.
\label{eq:QSW-UE_iteration_residual}
\end{equation}
The residual decreases approximately linearly on the logarithmic scale, indicating stable geometric convergence under the damped flow update. After 125 iterations, the final residual is
\begin{equation}
R^{(125)}
=
9.185\times10^{-8},
\end{equation}
which is below the stopping tolerance of $10^{-7}$. The resulting route flows therefore satisfy the numerical QSW-UE fixed-point condition to the prescribed accuracy.

The right panel shows the destination-arrival probability calculated at each flow iteration. Each point is obtained by solving the complete QSW evolution over the same horizon $0\leq t\leq50$ using the link flows and travel times from that iteration. The arrival probability initially equals approximately $97.47\%$, decreases as congestion and route flows are updated, and stabilizes at $P_G(T)=96.715\%$. The arrival probability becomes visually stable after approximately 20--30 iterations, whereas the stricter route-flow equilibrium condition requires 125 iterations.

This difference is important. Stability of the aggregate destination probability does not imply that the route-level flow distribution has reached equilibrium. Route flows may continue to be redistributed even when the total probability of reaching the destination changes only slightly. Therefore, QSW-UE convergence should be assessed using the route-flow residual in Equation~\eqref{eq:QSW-UE_iteration_residual}, rather than the destination probability alone.

\subsubsection{Hamiltonian Matrices}

For readability, the OD index and the dependence on the converged flow vector $x^\star$ are suppressed in this subsection. Thus, $H_C^{(p)}$ denotes $H_{C,w}^{(p)}(x^\star)$. Also, because the experiment contains only one OD pair, the OD index $w$ is suppressed and $\mathcal R$ denotes its set of six feasible routes.

\begin{wrapfigure}{r}[0pt]{0.55\linewidth}
    \centering
    \includegraphics[
        width=\linewidth,
        keepaspectratio
    ]{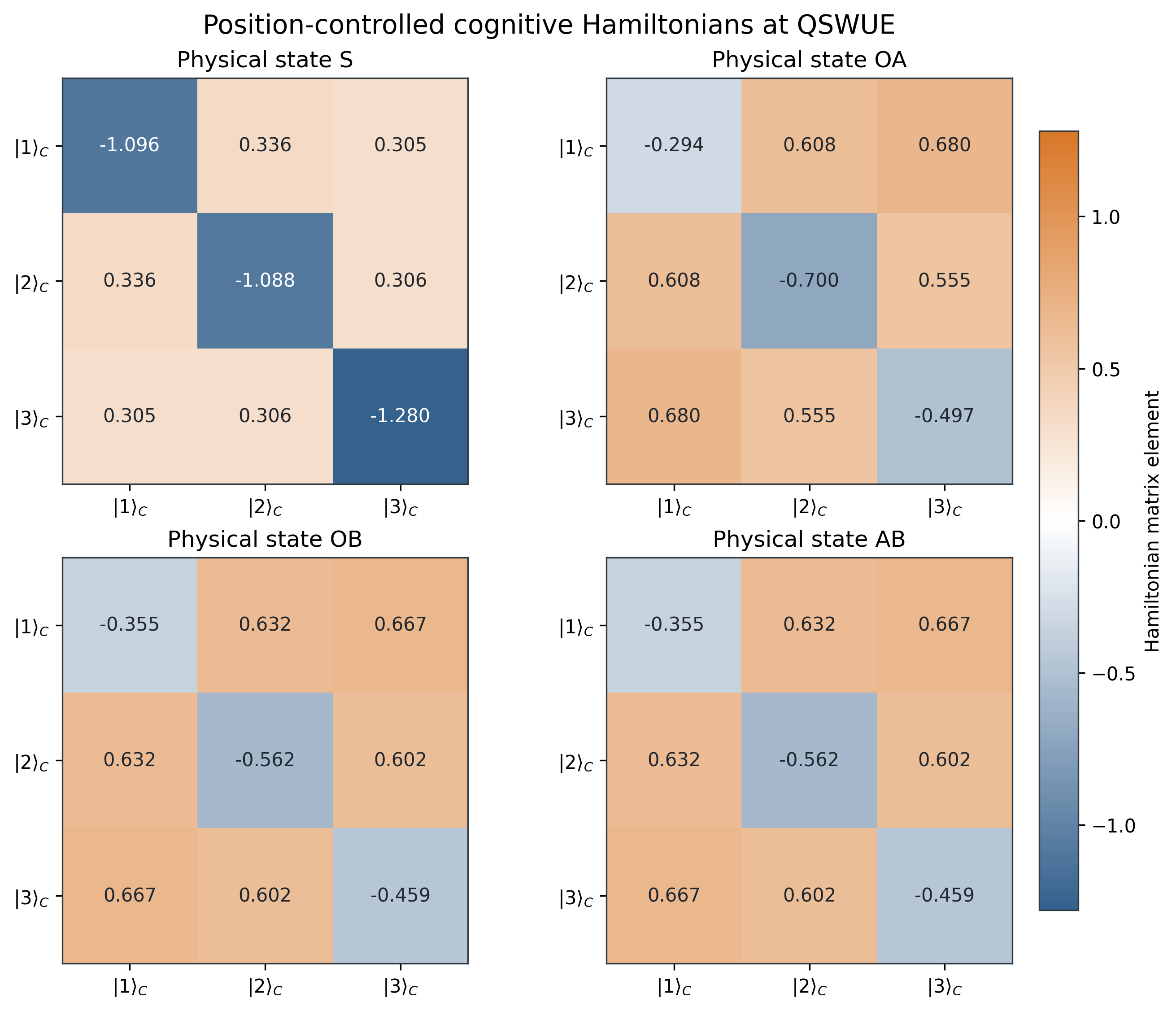}
    \captionsetup{
        font=footnotesize,
        skip=3pt
    }
    \caption{Position-controlled cognitive Hamiltonians at the converged QSW-UE. Diagonal elements represent cognitive valuations, while off-diagonal elements represent coupling between cognitive modes.}
    \label{fig:QSW-UE-hamiltonian-heatmaps}
\end{wrapfigure}

Figure~\ref{fig:QSW-UE-hamiltonian-heatmaps} shows the nonzero cognitive Hamiltonian matrices at the converged QSW-UE. Each panel corresponds to a different physical state. The physical state remains fixed, while the Hamiltonian commutator
generates coherent evolution within the cognitive state.

\Needspace{0.55\textheight}

\setlength{\columnsep}{12pt}
\setlength{\intextsep}{6pt}

The cognitive space has three basis modes, $|1\rangle_C$, $|2\rangle_C$, and $|3\rangle_C$. At the virtual origin state $S$, these modes correspond to the three first-link alternatives $OA$, $OB$, and $OC$, respectively. At state $OA$, the first two modes correspond to the physical successors $AB$ and $AD$. At states $OB$ and $AB$, they correspond to $BC$ and $BD$. When only two physical successors are available, the third cognitive mode is an auxiliary mode constructed from the mean cost and mean attractiveness of the two physical alternatives. It does not represent a third outgoing link.

The diagonal elements are defined from the relevant costs:
\begin{equation}
H_{kk}^{(p)}
=
\epsilon_k^{(p)}
=
-\eta_t c_{k\mid p},
\label{eq:hamiltonian_diagonal_interpretation}
\end{equation}
where $\eta_t=0.14$. Therefore, a higher cost produces a more negative diagonal value. These values are not probabilities. Only their relative differences affect the coherent evolution.

Here, $c_{k\mid p}$ denotes the cost assigned to cognitive mode $k$ at physical state $p$. At the virtual origin, it is the inclusive downstream cost associated with the corresponding first link alternative. At an internal decision state, it is the travel time of the corresponding successor link.

The off-diagonal elements,
\begin{equation}
H_{k\ell}^{(p)}
=
H_{\ell k}^{(p)}
=
h_{k\ell}^{(p)},
\qquad k\neq\ell,
\end{equation}
measure the coherent coupling between cognitive modes. A larger off-diagonal value represents stronger cognitive mixing between the two modes. It does not directly give the probability of selecting either physical link. Physical choice probabilities are obtained only after the cognitive state is processed by the POVM and the corresponding marked Lindblad jump occurs.

At the origin, all three cognitive modes represent physical first link alternatives. The resulting Hamiltonian is
\begin{equation}
H_C^{(s)}
=
\begin{bmatrix}
-1.095839 & 0.335501 & 0.304858\\
 0.335501 & -1.088423 & 0.305990\\
 0.304858 & 0.305990 & -1.279982
\end{bmatrix}.
\end{equation}

The diagonal value associated with $OC$ is the most negative because its inclusive downstream cost is the highest. The largest origin coupling is between the modes associated with $OA$ and $OB$:

\begin{equation}
h_{12}^{(s)}=0.335501.
\end{equation}

At physical state $OA$, the traveler chooses between $AB$ and $AD$. The Hamiltonian is
\begin{equation}
H_C^{(OA)}
=
\begin{bmatrix}
-0.293699 & 0.608440 & 0.680430\\
 0.608440 & -0.700013 & 0.555333\\
 0.680430 & 0.555333 & -0.496856
\end{bmatrix}.
\end{equation}
The diagonal value for $AD$ is more negative than that for $AB$ because the equilibrium travel time of $AD$ is higher. The largest off-diagonal element in all four matrices is
\begin{equation}
h_{13}^{(OA)}=0.680430.
\end{equation}

Because the third mode at $OA$ is an auxiliary cognitive mode, this value should be interpreted as coupling with the auxiliary mode rather than coupling with a third physical link.

The Hamiltonians at $OB$ and $AB$ are identical:
\begin{equation}
H_C^{(OB)}
=
H_C^{(AB)}
=
\begin{bmatrix}
-0.355352 & 0.632145 & 0.667422\\
 0.632145 & -0.561919 & 0.601929\\
 0.667422 & 0.601929 & -0.458636
\end{bmatrix}.
\end{equation}

This occurs because both states have the same physical successors, $BC$ and $BD$, and use the same downstream equilibrium travel times. Thus, the current numerical specification depends on the available successors and their costs, rather than on the link used to arrive at node $B$.

\paragraph{Main findings}

First, the nonzero off-diagonal elements confirm that the model contains coherent cognitive coupling. When only couplings between modes representing physical successor links are considered, the largest value is

\begin{equation}
h_{12}^{(OB)}
=
h_{12}^{(AB)}
=
0.632145,
\end{equation}
while the corresponding coupling at $OA$ is $0.608440$. These values show that the internal decision states have stronger local coupling than the virtual origin state.

Second, the smaller coupling values at $s$ partly result from the use of inclusive downstream costs at the origin, whereas the internal states use local downstream link costs. The difference should therefore not be interpreted directly as weaker traveler deliberation at the origin.

Third, only states with more than one feasible successor have nonzero Hamiltonians. The Hamiltonians at $OC$, $BC$, $AD$, $BD$, $CD$, and the destination $G$ are zero because these states require no local comparison.

Finally, the matrices shown in Figure~\ref{fig:QSW-UE-hamiltonian-heatmaps} are the unscaled cognitive Hamiltonians. Since the experiment uses $\omega=0.5$, their contribution to the QSW master equation is
\begin{equation}
-i(1-\omega)[H,\rho]
=
-0.5i[H,\rho].
\end{equation}

The maximum cognitive $l_1$ coherence observed during the experiment is

\begin{equation}
C_{l_1}^{\max}=0.296638.
\end{equation}

This value shows that cognitive coherence is present in the model.

\section{Conclusion}
\label{sec:Con}

This study developed a quantum stochastic walk user equilibrium framework that connects sequential route-choice behavior with congestion-dependent traffic assignment. The framework separates the traveler’s observable physical position from the latent cognitive state. Hamiltonian evolution represents coherent changes within the cognitive state, while POVMs convert that state into probabilities for feasible next link decisions. All physical movements are generated by directed Lindblad jump operators. The marked quantum jump construction consequently associates every completed trip with a unique ordered link-by-link route record. Coupling the resulting route probabilities with congestion-dependent link travel times produces a QSW user equilibrium.

The numerical experiment demonstrates the internal consistency of the proposed formulation and illustrates how its behavioral mechanism can produce equilibrium patterns that differ from those of the Fisk Logit SUE. With $\omega=0.5$, QSW-UE shifts traffic from direct destination links toward longer routes passing through node $C$. Route flows are not monotonically ordered by final route travel time because the QSW probabilities depend on the sequence of local decisions, rather than solely on the total cost of a completed route. In this synthetic setting, the redistribution increases the total system travel cost from $8783.64$ under the Fisk model to $9984.70$ under QSW-UE. This result should not be interpreted as evidence that QSW-UE produces a more efficient assignment. Instead, it shows that QSW-UE can generate behaviorally different congestion patterns that cannot be reproduced by applying a scalar Logit function directly to route costs. Furthermore, approximately $3.29\%$ of the unfinished probability mass, due to the nature of jumps, cannot walk to the final point within $T=50$. In the physical world, this can be explained as vehicles failing to reach their destination due to accidents or other reasons during their journey.

Future research should be evaluated on larger multi-OD networks with heterogeneous travelers, multiple information conditions, turn restrictions, and congestion. Computational work should develop more efficient equilibrium algorithms, and evaluating the mathematical analysis of fixed-point uniqueness and convergence would further strengthen the assignment framework. Also, we will test how cognitive coherence affects route choice by comparing the full model with versions that remove coherent evolution while keeping other settings unchanged. It will also examine the effects of local travel costs and the decision horizon.

\section*{Acknowledgment}
This work was supported by the Natural Sciences and Engineering Research Council of Canada. The research was also undertaken, in part, thanks to funding from the Canada Research Chairs Program. The authors would like to thank the support from The Platform for Digital and Quantum Innovation of Quebec (Sagarika Ghosh, Mohammad Kashfi) and IBM Quantum (Camille Brun-Jolicoeur). 

\section*{Declaration of Generative AI and AI-assisted technologies in the writing process}
During the preparation of this work, the author used ChatGPT-5 and 6 in order to do a grammar check. After using this tool, the author reviewed and edited the content as needed and takes full responsibility for the content of the publication.

\newpage
\bibliographystyle{elsarticle-harv}
\bibliography{ref}
\newpage

\end{document}